\documentclass[aps,prl,reprint,floatfix,flushbottom,amsmath,amssymb,longbibliography,bibnotes,nofootinbib]{revtex4-2}
\usepackage{graphicx}
\usepackage{bm}
\usepackage{slashed}
\usepackage{microtype}
\usepackage{needspace}
\usepackage[hidelinks,pdfusetitle]{hyperref}

\makeatletter
\renewcommand{\section}{\@startsection{section}{1}{\z@}
  {17pt plus 2pt minus 2pt}{10pt}{\normalfont\small\bfseries\centering}}
\makeatother

\begin{document}
\setcounter{secnumdepth}{1}
\title{Next-to-Next-to-Leading-Order QCD Prediction for the\texorpdfstring{\\}{ }Doubly Virtual Pion Transition Form Factor}
\author{Bo-Xuan Shi}
\email{shibx@pku.edu.cn}
\affiliation{Center for High Energy Physics, Peking University, Beijing 100871, China}
\date[]{}
\begin{abstract}
We present the first complete two-loop calculation of the leading-twist
hard coefficient for the doubly virtual pion transition form factor in the
$\overline{\mathrm{MS}}$ scheme, obtaining a fully analytic expression in
terms of Goncharov polylogarithms for general quark momentum fractions and
spacelike photon virtualities. By explicitly accounting for evanescent
operator mixing in naive dimensional regularization, we verify analytically
the finite renormalization relating the hard coefficients obtained in this
scheme and in Larin's prescription for $\gamma_5$. An independent
reconstruction based on the conformal operator product expansion reproduces the
diagrammatic result analytically. For representative pion distribution
amplitudes, the next-to-next-to-leading-order (NNLO) correction lowers the
form factor by about $2\%$ in the doubly hard region and substantially
reduces its residual scale dependence. We further derive an analytic NNLO
relation between the curvature of the normalized form factor at equal photon
virtualities and the second Gegenbauer moment of the pion distribution
amplitude, while higher Gegenbauer moments contribute only at higher orders
in the photon virtuality asymmetry.
\end{abstract}
\maketitle
\fontsize{10pt}{11.5pt}\selectfont
\addtolength{\abovedisplayskip}{-1pt}
\addtolength{\belowdisplayskip}{-1pt}

\section{Introduction}
\label{sec:intro}

\begingroup
\baselineskip=11.8pt\relax
\hyphenpenalty=300\relax
\spaceskip=2.95pt plus 1.5pt minus 1.2pt\relax
\begingroup
\hyphenpenalty=650\relax
\looseness=-1\relax
The two photon virtualities in the neutral-pion transition form factor (TFF)
provide independent kinematic variables with which to probe the internal
structure of the pion. For real photons, the axial anomaly fixes the TFF
normalization in the chiral limit~\cite{AdlerAnomaly,BellJackiw}, while the
two-photon decay width determines its magnitude for the physical
pion~\cite{PrimExII}. Alongside hadronic vacuum
polarization~\cite{BoccalettiHVP}, hadronic light-by-light scattering is
essential for precision predictions of the muon \mbox{$g-2$}, with its
pion-pole contribution governed by the doubly virtual
TFF~\cite{Hoferichter,MuonGTwoWP}. Although low photon virtualities dominate
this contribution~\cite{NyffelerWeight}, the large-virtuality behavior of
the TFF constrains its dispersive representation~\cite{Hoferichter}.
Most experimental measurements of the pion TFF involve one nearly real
photon~\cite{CELLO,CLEO,BaBar,Belle,BESIII}. Double-tag measurements allow
independent variation of both photon virtualities, as demonstrated in
$\eta'$ production~\cite{BaBarDoubleEtaPrime}. Lattice QCD provides
complementary access to the doubly spacelike pion TFF~\cite{Mainz,ETMC,BMW},
with individual photon virtualities reaching about $5.5\,\mathrm{GeV}^2$ in the
Mainz/CLS data~\cite{Hagelstein}.
\par\endgroup

\looseness=-1\relax
At large photon virtualities, the light-cone operator product expansion
(OPE) factorizes the leading-twist TFF into a perturbative hard coefficient
and the pion distribution amplitude
(DA)~\cite{EfremovRadyushkin,LepageBrodsky,BrodskyLepagePhoton,DiehlKrollVogt}.
At Born level, the singly virtual TFF probes an inverse moment of the DA to
which all even Gegenbauer moments contribute with equal
weight~\cite{DiehlKrollVogt}. At equal virtualities, the leading-twist TFF
depends only on the DA normalization. Between these limits, each Gegenbauer
moment $a_n$ first contributes at order $\omega^n$ in the virtuality
asymmetry \mbox{$\omega=(Q_1^2-Q_2^2)/(Q_1^2+Q_2^2)$} at fixed mean
virtuality~\cite{DiehlKrollVogt,MelicMullerPassek}. The curvature of the
normalized TFF at $\omega=0$ thus probes the DA shape exclusively through
$a_2$. Since this curvature remains nonzero even for $a_2=0$, a precise
determination of $a_2$ requires perturbative control over both the
normalization contribution and the coefficient multiplying $a_2$. Such a
determination would complement nonlocal lattice studies of light-meson
DAs~\cite{ZhangLatticeDA,HuaVectorDA,HuaLatticeDA,HolliganLatticeDA,CloetDA}, for which
NNLO matching is available in the pion channel~\cite{JiYaoZhangLatticeMatching}.

\pagebreak
\baselineskip=11.76pt\relax\looseness=1\relax
The one-loop hard coefficient is known for doubly virtual
kinematics~\cite{DiehlKrollVogt,DelAguilaChase,Kadantseva} and in the singly
virtual limit~\cite{Braaten,WangShenPion}. In the latter case, light-cone
sum rules have been used to estimate power corrections from the hadronic
component of the real photon~\cite{WangShenPion,ShenGaoLuMiaoPion}. Studies
within $k_T$ factorization have addressed radiative
corrections~\cite{NandiLiPionTFF,LiMishimaPionTFF,ChaiChengPionTFF}, joint
resummation~\cite{LiShenWangJoint}, and the definition of the
transverse-momentum-dependent pion wave function~\cite{LiWangTMD}.
At the two-loop level, Meli\'{c} et al. obtained predictions at finite $\omega$ in
conformal subtraction schemes and calculated the $\beta_0$-dependent
contribution in the $\overline{\mathrm{MS}}$ scheme~\cite{MelicMullerPassek}. Earlier work
included dressed-gluon calculations~\cite{GosdzinskyKivel,BelitskySchaefer}
and the singly virtual $n_f$ contribution~\cite{MelicBLM}. The complete
two-loop hard coefficient in $\overline{\mathrm{MS}}$ was subsequently obtained in the
singly virtual limit~\cite{BraunPion,GaoPion}, while at equal virtualities
it is fixed by the nonsinglet Wilson coefficient of the polarized Bjorken
sum
rule~\mbox{\cite{BjorkenPolarized1966,BjorkenPolarized1970,MuellerTwoPhoton,GorishnyLarin}}.
The remaining task was to determine the $\beta_0$-independent part of the
two-loop hard coefficient in the $\overline{\mathrm{MS}}$ scheme for arbitrary quark
momentum fractions and $0<|\omega|<1$.
More recently, the two-loop coefficient functions for double deeply virtual
Compton scattering were calculated for flavor-nonsinglet vector operators at
general photon virtualities~\cite{BraunDDVCS}. The pion TFF probes the
corresponding axial-vector channel, where the treatment of $\gamma_5$ in
dimensional regularization poses an \mbox{additional challenge}.

In this Letter, we determine the complete two-loop hard coefficient for the
doubly virtual pion TFF at general spacelike photon virtualities in the
$\overline{\mathrm{MS}}$ scheme. We perform the direct matching in two prescriptions for
$\gamma_5$ and independently reconstruct the coefficient from the conformal OPE.
Combining the hard coefficient with three-loop evolution of the pion DA, we
investigate the perturbative convergence of the TFF and compare our
predictions with lattice QCD. We further establish the analytic NNLO
relation between the curvature of the normalized TFF and $a_2$, and quantify
how increasing the photon virtuality asymmetry enhances the sensitivity to
individual \mbox{Gegenbauer moments}.

\endgroup
\Needspace{9\baselineskip}
\section{Factorization and matching}
\label{sec:factorization}

For an on-shell pion with $P=q_1+q_2$, we define the TFF by
\begin{align}
 &i\!\int d^4z\,e^{iq_1\cdot z}
   \langle 0|\mathsf T\{J_\mu(z)J_\nu(0)\}|\pi^0(P)\rangle\notag\\
 &\quad=-\epsilon_{\mu\nu\alpha\beta}q_1^\alpha q_2^\beta\,
        F_{\pi\gamma^*\gamma^*}(Q_1^2,Q_2^2),
 \label{eq:tffdefinition}
\end{align}
where $J_\mu=\sum_f e_f\bar q_f\gamma_\mu q_f$ and $e_f$ denotes the
fractional quark charge. We take $\epsilon_{0123}=+1$ and choose the pion
phase such that the TFF is positive at equal virtualities~\cite{Hoferichter}.
For $Q_i^2=-q_i^2>0$, we set $\bar Q^2=(Q_1^2+Q_2^2)/2$ and use $w=|\omega|$
by photon exchange symmetry. At large $\bar Q^2$ and fixed $w<1$, the leading-twist
TFF factorizes in the isospin limit as~\cite{BrodskyLepagePhoton,DiehlKrollVogt}
\begin{align}
 &F_{\pi\gamma^*\gamma^*}^{\mathrm{tw2}}(Q_1^2,Q_2^2)\notag\\
 &=\frac{\sqrt{2} f_\pi(e_u^2-e_d^2)}{\bar Q^2}
 \int_0^1 dx\,T(x,w,L_F,L_R)\phi_\pi(x,\mu_F).
 \label{eq:factorized}
\end{align}
We use the charged-current convention \mbox{$f_\pi\simeq130.5\,\mathrm{MeV}$} \cite{GaoPion,JiPionEM}
and normalize $T$ to the average of the two photon orderings.
Here $L_i=\ln(\bar Q^2/\mu_i^2)$ for the factorization and renormalization
scales $\mu_F$ and $\mu_R$. We expand $T=\sum_{\ell\ge0}a_s^\ell T^{(\ell)}$
with $a_s=\alpha_s(\mu_R)/(4\pi)$.

In the isospin limit, the charged and neutral pions share the same
leading-twist DA, which we define following Ref.~\cite{JiPionEM},
\begin{align}
 &\langle 0|\bar d(\lambda n)[\lambda n,0]\slashed n\gamma_5 u(0)
       |\pi^+(P)\rangle\notag\\
 &\qquad=i f_\pi (n\cdot P)\int_0^1dx\,e^{-i(1-x)\lambda\,n\cdot P}\phi_\pi(x,\mu_F),
 \label{eq:light-ray-da}
\end{align}
where $n^2=0$, $n\cdot P\ne0$, $[\lambda n,0]$ is a straight Wilson line,
and $x$ is the quark momentum fraction. We use the $\overline{\mathrm{MS}}$ scheme with
identical nonsinglet vector and axial-vector evolution
kernels~\cite{GaoPion,BraunAxial}. Symmetry under $x\leftrightarrow1-x$
implies, with $\xi_\pi=2x-1$,
\begin{equation}
 \phi_\pi(x,\mu)=6x(1-x)\!
 \sum_{n=0,2,\ldots}a_n(\mu)C^{(3/2)}_n(\xi_\pi).
 \label{eq:da}
\end{equation}
The local limit fixes $\int_0^1dx\,\phi_\pi(x,\mu)=a_0=1$. At tree~level,
\begin{equation}
 T^{(0)}(x,w)=\tfrac12\left[\frac{1}{1-w\xi_\pi}+\frac{1}{1+w\xi_\pi}\right]
 =\frac{1}{1-w^2\xi_\pi^2}.
 \label{eq:born}
\end{equation}

To determine $T^{(2)}$, we replace the pion in Eq.~\eqref{eq:tffdefinition}
by an on-shell color-singlet $q(xP)\bar q((1-x)P)$ pair with $P^2=0$.
Using the on-shell quark equations of motion, we reduce the antisymmetric
transverse component of the isovector amplitude in $d=4-2\epsilon$
dimensions to a single Dirac structure,
\begin{equation}
 \Gamma^{\mu\nu}=\tfrac12\slashed n[\gamma_\perp^\mu,\gamma_\perp^\nu]
 =\Gamma_A^{\mu\nu}+\Gamma_E^{\mu\nu}.
 \label{eq:gammas}
\end{equation}
Here $\perp$ denotes directions orthogonal to $P$ and $n$.
In naive dimensional regularization (NDR)~\cite{ChanowitzFurmanHinchliffe},
$\Gamma_A^{\mu\nu}=i\epsilon_\perp^{\mu\nu}\slashed n\gamma_5$, with
$\epsilon_\perp^{\mu\nu}=\epsilon^{\mu\nu\alpha\beta}P_\alpha n_\beta/(n\cdot P)$,
and $\Gamma_E^{\mu\nu}$ vanishes in four dimensions.
Choosing $n\cdot P=1$ for the matching, we define the light-ray operators
\begin{equation}
 O_i^{\mu\nu}(x)=\int\!\frac{d\lambda}{2\pi}\,
 e^{i(1-x)\lambda}
 \bar\psi(\lambda n)[\lambda n,0]\frac{\tau^3}{\sqrt2}
 \Gamma_i^{\mu\nu}\psi(0),
 \label{eq:light-ray-operators}
\end{equation}
where $\psi=(u,d)^T$ and $\tau^3=\mathrm{diag}(1,-1)$.

By Eq.~\eqref{eq:gammas}, both structures have the same bare coefficient
$A^{(\ell)}$ at $\ell$ loops. On-shell loop corrections to the bare operators
are scaleless in dimensional regularization. With
$O_i^{\rm ren}=\sum_j Z_{ij}\otimes O_j^{\rm bare}$, matching at
$\mu_F=\mu_R=\bar Q$ gives
\begin{equation}
 \sum_i T_i\mathbin{\widetilde{\otimes}} Z_{ij}
 =\sum_{\ell\ge0}(a_s Z_{\alpha_s})^\ell A^{(\ell)},\quad j=A,E.
 \label{eq:operator-matching}
\end{equation}
Here $(Z\otimes O)(t)=\int_0^1dx\,Z(x,t)O(x)$ and
$(c\mathbin{\widetilde{\otimes}} Z)(x)=\int_0^1dt\,c(t)Z(x,t)$, while $Z_{\alpha_s}$
renormalizes the coupling. Starting with $T_A^{(0)}=T_E^{(0)}=T^{(0)}$,
we obtain
\begin{equation}
\begin{aligned}[b]
 T_j^{(1)}&=A^{(1)}-\sum_i T_i^{(0)}\mathbin{\widetilde{\otimes}} Z_{ij}^{(1)},\\
 T_j^{(2)}&=A^{(2)}+Z_{\alpha_s}^{(1)}A^{(1)}
 -\sum_i\sum_{k=0}^1 T_i^{(k)}\mathbin{\widetilde{\otimes}} Z_{ij}^{(2-k)},
\end{aligned}
\label{eq:ndrm}
\end{equation}
where $i,j\in\{A,E\}$, $Z_{\alpha_s}^{(1)}=-\beta_0/\epsilon$, and
$\beta_0=(11C_A-4T_Fn_f)/3$.

In this basis, $Z_{AE}^{(1)}=0$ and $Z_{EE}^{(1)}=Z_{AA}^{(1)}$.
The nonsinglet evolution kernel in Eq.~\eqref{eq:s-da-evolution} of the \hyperref[sm:start]{Supplemental Material} fixes
$Z_{AA}$. The physical coefficient $T_A\equiv T_{\rm NDR}$ receives
contributions from $Z_{EA}^{(1)}$, which is finite, and $Z_{EA}^{(2)}$,
which contains a simple pole and a finite part. We retain $A^{(1)}$ and
$T_A^{(1)}$ through $O(\epsilon)$ since they multiply simple poles.
Using a separate infrared regulator, we fix the finite subtraction by
requiring the renormalized matrix element of $O_E$ to vanish as
\mbox{$d\to4$}~\mbox{\cite{BurasWeisz,DuganGrinstein,HerrlichNierste,BecherHill}}.
Our one- and two-loop mixing kernels agree with Refs.~\cite{WangShenPion}
and~\cite{GaoPion}, respectively. These kernels are independent of the
photon virtualities. We evaluate their convolutions with the partonic
coefficients for general $x$ and $w$.

In Larin's prescription for $\gamma_5$~\cite{Larin}, the full structure
$\Gamma_{\rm L}^{\mu\nu}=\Gamma^{\mu\nu}$ is retained in a single
light-ray operator $O_{\rm L}$~\cite{BraunAxial}. Matching the same bare
amplitude gives
\begin{equation}
 T_{\rm L}\mathbin{\widetilde{\otimes}} Z_{\rm L}
 =\sum_{\ell\ge0}(a_sZ_{\alpha_s})^\ell A^{(\ell)},
 \label{eq:larin-matching}
\end{equation}
where $Z_{\rm L}$ renormalizes $O_{\rm L}$. A finite renormalization $U$
restores the equality of the nonsinglet vector and axial-vector evolution
kernels~\cite{BraunAxial}. The operators and coefficients transform as
\begin{equation}
 O_A=U\otimes O_{\rm L},\qquad T_{\mathrm{NDR}}=T_{\rm L}\mathbin{\widetilde{\otimes}} U^{-1}.
 \label{eq:scheme-conversion}
\end{equation}
We verify the second relation analytically through two loops for general
$x$ and $w$ in each color channel. This agreement provides a nontrivial
check of the finite contributions from evanescent operator mixing in the
NDR matching.

\section{Two-loop hard coefficient}
\label{sec:kernel}

\begin{figure}[b]
\centering
\setlength{\abovecaptionskip}{6pt}
\includegraphics[width=\columnwidth]{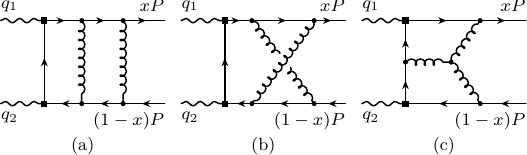}
\caption{Representative two-loop diagrams for the partonic amplitude with (a) parallel gluon exchange, (b) crossed gluon exchange,
and (c) a three-gluon vertex.}
\label{fig:sample-diagrams}
\end{figure}

We compute the bare coefficient $A^{(2)}$ common to Eqs.~\eqref{eq:operator-matching}
and \eqref{eq:larin-matching} using \textsc{FeynArts}~\cite{FeynArts} and
\textsc{FeynCalc}~\cite{FeynCalcOriginal,FeynCalcNine,FeynCalcNineThree,FeynCalcTen,FeynCalcTenTwo}.
Closed quark loops with one or two photon insertions cancel by charge
conjugation or the nonsinglet projection, respectively. Of the 271 diagrams
generated, 108 contribute. Figure~\ref{fig:sample-diagrams} shows representative topologies.
For the integration-by-parts reduction~\cite{Tkachov,ChetyrkinTkachov} we use the
block-triangular algorithm~\cite{LiuMaVacuum,GuanBlock} in \textsc{Blade}~\cite{Blade}
with finite-field reconstruction~\cite{VonManteuffelSchabinger,PeraroFiniteFields}.
This leaves 39 independent master integrals.

We transform their differential equations~\cite{Kotikov,GehrmannRemiddi} to canonical form~\cite{Henn} using
Meyer's algorithm~\cite{MeyerCanonical} in \textsc{CANONICA}~\cite{CANONICA}
and repeat the construction with \textsc{CANON}~\cite{JianCANON}.
At fixed $x$, the canonical integrals $\bm J$ obey
\begin{equation}
 \partial_w\bm J=\epsilon\sum_{\ell\in\mathcal A_w}
     \frac{\bm R_\ell(x)}{w-\ell}\bm J,\quad
 \mathcal A_w\subseteq\{0,\,\pm1,\,\pm1/\xi_\pi\}.
 \label{eq:de}
\end{equation}
For $Q_1^2\ge Q_2^2$, the full system admits the alphabet of
Ref.~\cite{BraunDDVCS} under the substitution $(w,z)\to(w,w\xi_\pi)$.
At $w=0$, massless propagator integrals yield the boundary vector $\bm J_0$
in terms of Gamma functions, with $\bm R_0\bm J_0=0$ as required by regularity.
Iterative integration in $\epsilon$ gives Goncharov polylogarithms
(GPLs)~\cite{Goncharov,GoncharovIterated}. Both sets of canonical bases give
identical results within each $\gamma_5$ prescription. An independent reduction
and numerical evaluation by auxiliary mass flow~\cite{AMFOriginal,AMFLoopPhaseSpace,AMFIterative,AMFLinearAlgebra}
with \textsc{AMFlow}~\cite{AMFlow,AMFlowTwo} confirm each color component
at $(x,w)=(1/3,1/2)$ and $\mu_F=\mu_R=\bar Q$.

We decompose the NDR result as
\begin{equation}
 T^{(2)} = C_F^2 T_{\rm P}^{(2)}+C_F(C_A-2C_F)T_{\rm NP}^{(2)}
                  +C_F\beta_0 T_\beta^{(2)},
 \label{eq:color}
\end{equation}
where $C_F=(N_c^2-1)/(2N_c)$, $C_A=N_c$, and $T_F=1/2$.
The GPLs reach weight four in the planar and nonplanar terms and weight
three in the $\beta_0$ term. Collinear poles cancel in each color channel,
and the logarithms in Eq.~\eqref{eq:scale} compensate DA evolution and
coupling running through $O(a_s^2)$. The full analytic result is given
in Sec.~\ref{sec:s-gplkernel}.
Our $\beta_0$ term agrees analytically with Ref.~\cite{MelicMullerPassek}
for general $x$ and $w$.
At equal virtualities ($w=0$), we obtain $T_{\rm P}^{(2)}=17/2$,
$T_{\rm NP}^{(2)}=-1$, and $T_\beta^{(2)}=-6+3L_R$, independently of $x$
and $\mu_F$. Their combination in Eq.~\eqref{eq:color} reproduces the
nonsinglet Wilson coefficient of the polarized Bjorken sum rule~\cite{GorishnyLarin}.
In the singly virtual limit ($w\to1$) at fixed $0<x<1$, our result reduces
to harmonic polylogarithms and agrees analytically with
Refs.~\cite{BraunPion,GaoPion} for each color structure after accounting
for the different normalization and scale conventions.

We independently reconstruct the full two-loop coefficient using
the conformal OPE at the QCD critical point~\cite{BraunPion,MuellerTwoPhoton,BraunManashovCritical}.
Since the invariant light-ray kernels are independent of the
photon virtualities~\cite{BraunDDVCS}, we can determine their planar and
$\beta_0$ terms by matching to polarized nonsinglet
deep-inelastic scattering (DIS)~\cite{ZijlstraVanNeerven,MochDIS,BorsaDIS}.
For the nonplanar kernel, we combine the discontinuity of the singly virtual
hard coefficient~\cite{BraunPion} with the large-spin behavior of the vector
kernel~\cite{BraunDDVCS}. To return to four dimensions, we calculate the
$O(\epsilon)$ term of the one-loop hard coefficient~\cite{BraunPion,BraunDDVCS}.
The two approaches agree analytically for general $x$ and $w$ in each
color channel (see Sec.~\ref{sec:s-conformal}).

\section{Phenomenology}
\label{sec:phenomenology}

\begin{figure}[b]
\centering
\setlength{\abovecaptionskip}{6pt}
\includegraphics[width=\columnwidth]{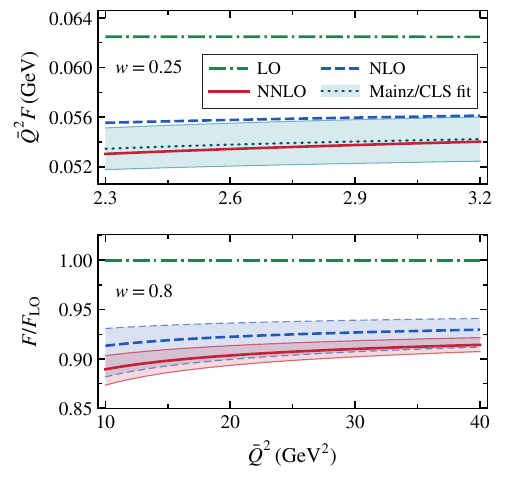}
\caption{Leading-twist predictions for the doubly virtual pion TFF $F$.
The upper panel shows the central predictions for $\bar Q^2 F$ at $w=0.25$ and
the Mainz/CLS lattice fit. The lattice band propagates the covariance of the
modified $z$-expansion coefficients. The lower panel shows $F/F_{\rm LO}$
at $w=0.8$, with the denominator evaluated at the central scales.
The NLO and NNLO bands show joint renormalization- and factorization-scale
variation with the DA input held fixed.}
\label{fig:order}
\end{figure}

For our reference DA we take $a_2(\mu_0)=0.116^{+0.019}_{-0.020}$ at
$\mu_0=2\,\mathrm{GeV}$ from the $N_f=2+1$ RQCD lattice determination (addendum to
Ref.~\cite{RQCD}). We set higher Gegenbauer moments to zero at $\mu_0$ and retain
those generated by evolution. At all three orders, we use five-loop running
with four massless flavors~\cite{TarasovBeta,LarinVermaserenBeta,VanRitbergenBeta,BaikovBeta,HerzogBeta} and $\alpha_s^{(4)}(3\,\mathrm{GeV})=0.253$~\cite{NakayamaAlpha}.
We evolve the DA at LO, NLO, and NNLO with the one-, two-, and three-loop
Efremov--Radyushkin--Brodsky--Lepage kernels~\cite{EfremovRadyushkin,LepageBrodsky,BraunAxial,DittesRadyushkin,SarmadiERBL,KatzERBL,MikhailovRadyushkin,BelitskyFreundMuller,BraunERBL},
respectively. We solve Eq.~\eqref{eq:s-da-evolution} for even moments through
$n=32$ following Secs.~4 and 6 of Ref.~\cite{BraunERBL}. The full three-loop
momentum-space kernel is given in Ref.~\cite{ChenJiShiWangERBL}.
Our central scales are $\mu_R=\mu_F=\bar Q$. For the seven-point scale
variation we take $\mu_{R,F}/\bar Q\in\{1/2,1,2\}$ with $1/2\le\mu_R/\mu_F\le2$,
keeping the DA input at $\mu_0$ fixed.

\begingroup
\baselineskip=11.8pt\relax
The upper panel of Fig.~\ref{fig:order} compares the leading-twist TFF with
the Mainz/CLS continuum fit~\cite{Mainz} at \mbox{$w=0.25$}. At $(Q_1^2,Q_2^2)=(4,2.4)\,\mathrm{GeV}^2$,
the NNLO correction lowers $\bar Q^2 F$ from $0.0561$ to $0.0540\,\mathrm{GeV}$,
close to the lattice value $0.0542(18)\,\mathrm{GeV}$. Power corrections may
still be significant at these virtualities.
The lower panel of Fig.~\ref{fig:order} illustrates the perturbative convergence
at $w=0.8$ and \mbox{$\bar Q^2=10$--$40\,\mathrm{GeV}^2$}, where the smaller virtuality
$Q_{\min}^2=(1-w)\bar Q^2$ ranges from $2$ to $8\,\mathrm{GeV}^2$.
The NNLO correction lowers the NLO prediction by \mbox{$1.7\%$--$2.6\%$} for
the reference DA. The relative correction depends only weakly on the DA shape.
At $\bar Q^2=30\,\mathrm{GeV}^2$, we find reductions of $1.80\%$ for the reference DA
and $1.82\%$ and $1.74\%$ for models III and IV of Ref.~\cite{JiPionEM},
based on nonlocal sum rules and lattice QCD, respectively~\cite{BakulevNonlocal,CloetDA}.
For all three DAs, the NNLO correction reduces the width of the
scale-variation band by about \mbox{$40\%$--$55\%$} over the doubly hard region
explored here, $\bar Q^2=10$--$40\,\mathrm{GeV}^2$ and $Q_{\min}^2\ge2\,\mathrm{GeV}^2$.

\addtolength{\abovedisplayskip}{3pt}
\addtolength{\belowdisplayskip}{3pt}
To probe individual Gegenbauer moments, we vary $w$ at fixed $\bar Q^2$
and normalize the leading-twist TFF to its value at equal virtualities.
Writing $F^{\mathrm{tw2}}(\bar Q^2,w)$ for the form factor at
$Q_{1,2}^2=(1\pm w)\bar Q^2$, we define
\begin{align}
 R(w)&=\frac{F^{\mathrm{tw2}}(\bar Q^2,w)}{F^{\mathrm{tw2}}(\bar Q^2,0)}
     =r_0(w)+\sum_{n=2,4,\ldots}r_n(w)a_n(\mu_0)\notag\\*
     &=1+R_2\,w^2+O(w^4).
 \label{eq:R}
\end{align}
We evaluate the numerator and denominator at the same scales, truncate
both at the same order, and take their ratio without reexpanding in $a_s$.
The decay constant and charge factors cancel. The denominator depends on
the DA only through $a_0=1$, so $R$ remains linear in the input moments.
The light-cone OPE implies \mbox{$r_n(w)=O(w^n)$}~\cite{DiehlKrollVogt,MuellerTwoPhoton}. Thus the quadratic coefficient $R_2=R''(0)/2$
probes the DA shape exclusively through $a_2$. At Born level,
$R_2=1/5+12a_2(\mu_F)/35$. For $N_c=3$, $n_f=4$, and $\mu_R=\mu_F=\bar Q$,
our two-loop result gives
\begin{equation}
 R_2^{\mathrm{NNLO}}
 =\frac{C_0+C_2\,a_2(\bar Q)}{1-4a_s-52a_s^2},
 \label{eq:r2-nnlo}
\end{equation}
where $a_s=\alpha_s(\bar Q)/(4\pi)$, $\zeta_3=\zeta(3)$, and
\setlength{\belowdisplayskip}{-2.75pt}
\begin{equation}
\begin{aligned}[b]
 C_0&=\frac15-\frac43 a_s-\frac{2791}{135}a_s^2,\\
 C_2&=\frac{12}{35}+\frac47 a_s
 +\left(\frac{651811}{17010}-\frac{3728}{105}\zeta_3\right)a_s^2.
\end{aligned}
\label{eq:r2-coefficients}
\end{equation}
\par\endgroup

\begin{figure}[tb]
\centering
\setlength{\abovecaptionskip}{6pt}
\includegraphics[width=\columnwidth]{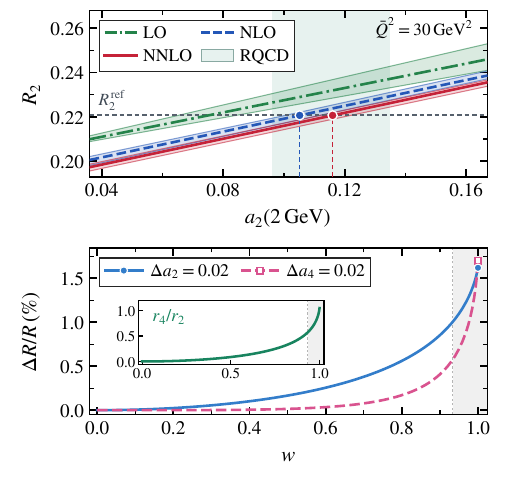}
\caption{Leading-twist sensitivity to the pion DA at $\bar Q^2=30\,\mathrm{GeV}^2$.
The upper panel shows $R_2$ versus $a_2(2\,\mathrm{GeV})$ with scale-variation bands.
The dots and vertical guides give the NLO and NNLO values of $a_2$ at
$R_2^{\rm ref}$, the central NNLO prediction for $a_2=0.116$.
The vertical band shows the RQCD input range.
The lower panel shows the relative change in $R$ at NNLO and central scales
when $a_2$ or $a_4$ at $2\,\mathrm{GeV}$ increases by $0.02$.
The inset shows the ratio $r_4(w)/r_2(w)$ of the two responses.
Shading marks $Q_{\min}^2<2\,\mathrm{GeV}^2$. The markers at $w=1$ use the singly virtual coefficient.}
\label{fig:omega2-coefficient}
\end{figure}

\Needspace*{4\baselineskip}
After evolving $a_2$ from $\mu_0$ to $\bar Q$, we find that the NNLO
correction mainly shifts the intercept of $R_2$ as a function of
$a_2(\mu_0)$ (Fig.~\ref{fig:omega2-coefficient}, upper panel).
At $\bar Q^2=30\,\mathrm{GeV}^2$ the intercept decreases from $0.1901$ to $0.1868$,
while the slope changes by only $0.5\%$, from $0.2907$ to $0.2922$.
The lower intercept thus shifts $a_2(\mu_0)$ upward at fixed $R_2$.
As a theoretical benchmark, we fix $R_2$ to the central NNLO prediction
$R_2^{\rm ref}=0.220664$ for the reference DA and obtain
$a_2(2\,\mathrm{GeV})=0.105$ at NLO and $0.116$ at NNLO.
The shift of $0.011$ amounts to about half the RQCD uncertainty~\cite{RQCD}.
The corresponding scale intervals are $[0.1004,0.1118]$ and
$[0.1119,0.1220]$. The NNLO interval is about $12\%$ narrower.
An extraction from data would also require control of power corrections.

The lower panel of Fig.~\ref{fig:omega2-coefficient} shows how the
sensitivity of $R$ to individual moments changes with $w$ at NNLO.
At $w=0.6$, increasing $a_2(\mu_0)$ by $0.02$ raises $R$ by $0.26\%$.
The response to the same increase in $a_4(\mu_0)$ is only $14\%$ as large.
At $w=0.8$, the two responses reach $0.56\%$ and $0.17\%$, respectively,
increasing the ratio $r_4/r_2$ to $0.30$ (inset). They become comparable in the
singly virtual limit~\cite{BraunPion,GaoPion}, consistent with the equal weights of even
Gegenbauer moments in the inverse moment of the DA at Born level~\cite{DiehlKrollVogt}.
Moderate asymmetries preferentially probe $a_2$, although resolving a
shift of $0.02$ requires subpercent precision in $R$. Larger asymmetries
enhance sensitivity to higher moments \mbox{while reducing $Q_{\min}^2$.}

\Needspace*{6\baselineskip}
\section{Conclusions}

We have obtained the complete two-loop $\overline{\mathrm{MS}}$ hard coefficient for the
leading-twist pion TFF in terms of Goncharov polylogarithms for general
quark momentum fractions and spacelike photon virtualities. By accounting
for evanescent operator mixing in NDR, we have verified analytically, for
each color structure, the finite renormalization relating the NDR and Larin
results. An independent reconstruction from the conformal OPE reproduces
the complete diagrammatic result.
A natural extension of this work is the calculation of three-loop hard
coefficients for the singly virtual pion TFF and for deeply virtual
Compton scattering in the flavor-nonsinglet channel.

For representative pion DAs, the NNLO correction lowers the leading-twist
TFF by about $2\%$ relative to NLO at sizable photon virtuality asymmetries
and reduces the width of the scale-variation band by about a factor of
two over much of the doubly hard region studied. We have also
derived an analytic NNLO relation between the curvature of the normalized
TFF at equal photon virtualities and $a_2$, independent of higher
Gegenbauer moments. For a fixed reference curvature at $\bar Q^2=30\,\mathrm{GeV}^2$,
the NNLO correction shifts the inferred $a_2(2\,\mathrm{GeV})$ upward by $0.011$,
about half the RQCD uncertainty. A combined
analysis of the doubly virtual TFF, the pion electromagnetic form
factor~\cite{JiPionEM}, and lattice QCD determinations~\cite{ZhangLatticeDA,HuaLatticeDA,HolliganLatticeDA,CloetDA,JiYaoZhangLatticeMatching}
would enable a precision test of the universality of the leading-twist pion DA.

\Needspace{9\baselineskip}
\medskip\noindent\textbf{Note added.}
After the first version of this Letter appeared on arXiv, Chen
et al.~\cite{ChenFengJiaTang} submitted a preprint reporting an independent
NNLO calculation of the doubly virtual pion TFF using the
Kr{\"a}nkl--Manashov scheme. Upon conversion to the $\overline{\mathrm{MS}}$ scheme and
adjustment for the different normalization conventions, the two-loop
hard coefficients agree analytically for general $x$ and $w$ at a common
renormalization and factorization scale.

\Needspace*{7\baselineskip}
\medskip\begin{acknowledgments}\noindent\textbf{Acknowledgments.}\space
The author thanks Yu-Ming Wang for helpful discussions. This work was supported
by the National Natural Science Foundation of China under Grant~Nos.~12325503
and 12647170.
\end{acknowledgments}

\Needspace{6\baselineskip}
\medskip
\noindent\textbf{Data availability.}
The analytic two-loop hard coefficient is given
in the \hyperref[sec:s-gplkernel]{Supplemental Material}. The lattice TFF
fit and pion DA inputs are taken \mbox{from Refs.~\cite{Mainz,RQCD,JiPionEM}}.

\medskip
\noindent\textbf{Disclosure.}
The author declares no conflict of interest.

\renewcommand{\bibsection}{\section*{\refname}}
\renewcommand{\bibfont}{\interlinepenalty=10000\relax
  \fontsize{9pt}{10.4pt}\selectfont\spaceskip=3pt plus 2.2pt minus 1pt\relax}
\setlength{\bibsep}{.9pt plus .6pt minus .3pt}
\Needspace{4\baselineskip}
\nocite{RemiddiVermaseren,PanzerHyperlogs,FTW}
\bibliography{references}
\par\vfill

\onecolumngrid
\clearpage
\setcounter{section}{0}
\setcounter{equation}{0}
\setcounter{table}{0}
\renewcommand{\thetable}{S\arabic{table}}
\renewcommand{\theHtable}{supp.\arabic{table}}
\renewcommand{\thesection}{S\arabic{section}}
\renewcommand{\theequation}{S\arabic{equation}}
\renewcommand{\theHsection}{supp.\arabic{section}}
\renewcommand{\theHequation}{supp.\arabic{equation}}

\raggedbottom
\normalsize
\fontsize{10pt}{11.5pt}\selectfont
\setlength{\parskip}{0pt}
\setlength{\jot}{1pt}
\section*{Supplemental Material}\label{sm:start}

\begingroup
\setlength{\abovedisplayskip}{3pt plus 1pt minus 1pt}
\setlength{\belowdisplayskip}{3pt plus 1pt minus 1pt}
\setlength{\abovedisplayshortskip}{2pt plus 1pt minus 1pt}
\setlength{\belowdisplayshortskip}{2pt plus 1pt minus 1pt}
\section{Analytic two-loop hard coefficient}
\label{sec:s-gplkernel}

We use the $\overline{\mathrm{MS}}$ scheme with NDR for $\gamma_5$ and define the nonsinglet evolution kernel by
\begin{align}
\mu\frac{d\phi_\pi(t,\mu)}{d\mu}
 &=-\int_0^1 dx\,H(x,t,\mu)\phi_\pi(x,\mu),\notag\\*
H(x,t,\mu)
 &=a_s(\mu)H^{(0)}(x,t)+a_s^2(\mu)H^{(1)}(x,t)+\cdots,
 \qquad a_s(\mu)=\frac{\alpha_s(\mu)}{4\pi}.
\label{eq:s-da-evolution}
\end{align}
With $t^{(\ell)}(x,w)=T^{(\ell)}(x,w,0,0)$ for $\ell=1,2$, the renormalization group equations give
\begin{align}
T^{(1)}
 &=t^{(1)}-\frac{L_F}{2}T^{(0)}\mathbin{\widetilde{\otimes}} H^{(0)},\notag\\*
T^{(2)}
 &=t^{(2)}-\beta_0 L_R T^{(1)}
 -\frac{L_F}{2}\bigl(t^{(1)}\mathbin{\widetilde{\otimes}} H^{(0)}+T^{(0)}\mathbin{\widetilde{\otimes}} H^{(1)}\bigr)
 +\frac{L_F^2}{8}T^{(0)}\mathbin{\widetilde{\otimes}}\bigl(H^{(0)}\otimes H^{(0)}-2\beta_0H^{(0)}\bigr).
\label{eq:scale}
\end{align}
The central-scale one-loop coefficient~\cite{DiehlKrollVogt} reads
\begin{align}
t^{(1)}(x,w)
 &=C_F T^{(0)}(x,w)\biggl[\frac{1}{2w^2(1-\xi_\pi^2)}
 \sum_{\omega=\pm w}\Bigl\{
 (1+z)\ln(1-z)
 \bigl[2(1+z)-3w^2-z^2+(2w^2-z^2-1)\ln(1-z)\bigr]\notag\\*
 &\qquad +(1-\omega)\ln(1-\omega)
 \bigl[-2(1+3\omega+2z^2)+(1+2\omega+z^2)\ln(1-\omega)\bigr]
 \Bigr\}-9\biggr].
\label{eq:central-one-loop}
\end{align}
Here $z=\omega\xi_\pi$ in the sum and $t^{(1)}(x,0)=-3C_F$.

In the color decomposition of Eq.~\eqref{eq:color}, the components of $t^{(2)}(x,w)$ are
\begin{equation}
\begin{aligned}[b]
t_i^{(2)}(x,w)&=
 \frac{N_i(x,w)+N_i(1-x,w)+N_i(x,-w)+N_i(1-x,-w)}
      {288w^2(1-\xi_\pi^2)(1-w^2\xi_\pi^2)},
 \qquad i=\mathrm{P},\beta,\\
t_{\mathrm{NP}}^{(2)}(x,w)&=
 \frac{N_{\mathrm{NP}}(x,w)+N_{\mathrm{NP}}(1-x,w)
       -N_{\mathrm{NP}}(x,-w)-N_{\mathrm{NP}}(1-x,-w)}
      {144w^3(1-\xi_\pi^2)(1-w^2\xi_\pi^2)}.
\end{aligned}
\label{eq:compact-kernel}
\end{equation}
In each term, the arguments of $N_i(x,\omega)$ determine $\xi_\pi=2x-1$
and $z=\omega\xi_\pi$. Equation~\eqref{eq:compact-kernel} makes the symmetries
under $x\leftrightarrow1-x$ and photon exchange manifest.
The planar and $\beta_0$ numerator combinations start at $w^2$ and the
nonplanar combination at $w^3$, so all three ratios are regular at $w=0$.

We define the Goncharov polylogarithms recursively by
\begin{equation}
G(\ell_1,\ldots,\ell_k;y)
=\int_0^y\frac{dt}{t-\ell_1}G(\ell_2,\ldots,\ell_k;t),\qquad
G(\varnothing;y)=1,\qquad
G(0^k;y)=\frac{\ln^k y}{k!}.
\label{eq:gdef}
\end{equation}
We write $N_i=N_i^{\mathrm{HPL}}+N_i^{\mathrm{mix}}$ and $\zeta_k=\zeta(k)$.
The first term involves harmonic polylogarithms~\cite{RemiddiVermaseren} of
$\omega$ or $z$, written as GPLs with letters in $\{0,\pm1\}$.
Each GPL in the second term has argument $\omega$ and at least one letter
$\pm1/\xi_\pi$. As $x\to1/2$, these letters tend to infinity and all mixed GPLs vanish.

\setlength{\jot}{0pt}
\allowdisplaybreaks[2]

\begin{subequations}\label{eq:numerator-planar}

\begin{flalign}
 &N_{\rm P}^{\rm HPL}(x,\omega)= 3(864 \zeta_3+701) (\omega-z) (\omega+z) &&\notag\\
 &\hspace{3.5em}+4(1+\omega)(1-2\omega+z^2)\bigl[934G(-1;\omega) -168G(-1,-1;\omega) -54G(-1,-1,-1;\omega) &&\notag\\*
 &\hspace{4.5em}+144G(-1,-1,-1,-1;\omega) -72G(-1,-1,0,-1;\omega) +81G(-1,-1,1;\omega) &&\notag\\*
 &\hspace{4.5em}-72G(-1,-1,1,1;\omega) +54G(-1,0,-1;\omega) +72G(-1,0,-1,-1;\omega) -162G(-1,1;\omega) &&\notag\\*
 &\hspace{4.5em}+108G(-1,1,-1;\omega) -72G(-1,1,-1,1;\omega) -222G(0,-1;\omega) +162G(0,-1,-1;\omega) &&\notag\\*
 &\hspace{4.5em}-144G(0,-1,-1,-1;\omega) +162G(0,0,-1;\omega) -144G(0,0,-1,-1;\omega) -72G(0,0,0,-1;\omega)\bigr] &&\notag\\
 &\hspace{3.5em}+72(\omega+1) \bigl(1-z^2\bigr)\bigl[16G(-1,-1;\omega) -4G(-1,-1,-1;\omega) +2G(-1,-1,-1,1;\omega) &&\notag\\*
 &\hspace{4.5em}-2G(-1,-1,0,1;\omega) -2G(-1,0,-1,1;\omega) -G(-1,0,1;\omega) -G(-1,1;\omega) +7G(0,-1;\omega)\bigr] &&\notag\\
 &\hspace{3.5em}+72\omega(1-z^2)\bigl[8G(-1,0,-1,1;\omega) +4G(-1,0,1,-1;\omega) -4G(-1,0,1,1;\omega) +8G(-1,1,-1,-1;\omega) &&\notag\\*
 &\hspace{4.5em}-8G(-1,1,-1,1;\omega) -4G(-1,1,0,-1;\omega) +4G(-1,1,0,1;\omega) -7G(0,-1,1;\omega)\bigr] &&\notag\\
 &\hspace{3.5em}-36\bigl(1-z^2\bigr)\bigl[47G(-1;z) +14G(-1,-1;z) -G(-1,-1,1;\omega) +8G(-1,0,1;\omega) &&\notag\\*
 &\hspace{4.5em}+8G(-1,1,-1;\omega) -20G(-1,1,1;\omega) +8G(-1,1,1,1;\omega) -8G(0,-1,-1;z) &&\notag\\*
 &\hspace{4.5em}+8G(0,-1,-1;\omega) -18G(0,-1,1;\omega) -4G(0,0,-1;z) +8G(0,0,-1;\omega)\bigr] &&\notag\\
 &\hspace{3.5em}+18(1+z)(1-z^2)\bigl[189G(-1;z) -2G(-1,-1;z) -16G(-1,0,-1;z) -28G(0,-1;z) +4G(0,0,-1;z)\bigr] &&\notag\\
 &\hspace{3.5em}+144(1-z)(1-\omega^2)\bigl[6G(-1,-1,-1;z) -4G(0,-1,-1,-1;z) +G(0,0,0,-1;z)\bigr] &&\notag\\
 &\hspace{3.5em}-2(z-1) \bigl(2 \omega^2-z^2-1\bigr)\bigl[167G(-1;z) -294G(-1,-1;z) -432G(-1,-1,-1;z) &&\notag\\*
 &\hspace{4.5em}+864G(-1,-1,-1,-1;z) +288G(-1,0,-1,-1;z) -144G(-1,0,0,-1;z) &&\notag\\*
 &\hspace{4.5em}-444G(0,-1;z) -144G(0,-1,0,-1;z) +324G(0,0,-1;z)\bigr] &&\notag\\
 &\hspace{3.5em}+36(1-\omega)(1-z^2)\bigl[G(-1,-1,1;\omega) +4G(-1,0,0,1;\omega) +8G(0,-1,-1,-1;\omega) &&\notag\\*
 &\hspace{4.5em}-4G(0,-1,-1,1;\omega) +4G(0,-1,0,1;\omega) -8G(0,-1,1,1;\omega) +2G(0,0,-1;\omega) &&\notag\\*
 &\hspace{4.5em}+8G(0,0,-1,-1;\omega) -4G(0,0,-1,1;\omega) +4G(0,0,0,-1;\omega)\bigr] &&\notag\\
 &\hspace{3.5em}+36\bigl(-2 \omega^2+z^2+1\bigr)\bigl[3G(-1,-1,1;\omega) +12G(-1,1,1;\omega) -8G(-1,1,1,-1;\omega)\bigr] &&\notag\\
 &\hspace{3.5em}+144(1-z)(\omega^2-z^2)\bigl[6G(0,-1,-1;z) -4G(0,0,-1,-1;z) -3G(0,0,0,-1;z)\bigr] &&\notag\\
 &\hspace{3.5em}-72(\omega+1) \bigl(48 \omega \zeta_3-71 \omega-24 z^2 \zeta_3-24 \zeta_3+71\bigr) G(-1;\omega) &&\notag\\
 &\hspace{3.5em}-1728(z-1) \zeta_3 \bigl(2 \omega^2-z^2-1\bigr) G(-1;z). &&\label{eq:numerator-planar-hpl}
\end{flalign}

\Needspace{4\baselineskip}

\begin{flalign}
 &N_{\rm P}^{\rm mix}(x,\omega)= -384(1+\omega)(1-2\omega+z^2) G(-1,-1/\xi_\pi;\omega) &&\notag\\
 &\hspace{3.5em}-288(\omega+1) \bigl(1-z^2\bigr)\bigl[G(-1,-1,-1/\xi_\pi;\omega) -G(-1,0,-1/\xi_\pi;\omega)\bigr] &&\notag\\
 &\hspace{3.5em}-288(1+z)(1-z^2)\bigl[3G(-1/\xi_\pi,-1;\omega) -G(-1/\xi_\pi,-1,-1/\xi_\pi;\omega) &&\notag\\*
 &\hspace{4.5em}-G(-1/\xi_\pi,0,-1;\omega) -G(-1,-1/\xi_\pi,-1;\omega) -G(-1,-1,-1/\xi_\pi;\omega)\bigr] &&\notag\\
 &\hspace{3.5em}+144(1-z)(1-\omega^2)\bigl[9G(-1/\xi_\pi,-1;\omega) -6G(-1/\xi_\pi,-1,-1;\omega) &&\notag\\*
 &\hspace{4.5em}+2G(-1,-1/\xi_\pi;\omega) -6G(-1,-1/\xi_\pi,-1/\xi_\pi;\omega) +3G(-1,-1,-1/\xi_\pi;\omega) &&\notag\\*
 &\hspace{4.5em}-3G(-1,0,-1/\xi_\pi;\omega) -6G(0,-1/\xi_\pi,-1;\omega) -G(0,-1,-1/\xi_\pi;\omega)\bigr] &&\notag\\
 &\hspace{3.5em}-288(z-1) \bigl(2 \omega^2-z^2-1\bigr)\bigl[3G(-1/\xi_\pi,-1/\xi_\pi,-1;\omega) -2G(-1/\xi_\pi,-1/\xi_\pi,-1,-1;\omega) &&\notag\\*
 &\hspace{4.5em}+3G(-1/\xi_\pi,-1,-1/\xi_\pi;\omega) -2G(-1/\xi_\pi,-1,-1/\xi_\pi,-1/\xi_\pi;\omega) -G(-1/\xi_\pi,-1,-1,-1/\xi_\pi;\omega) &&\notag\\*
 &\hspace{4.5em}-G(-1/\xi_\pi,-1,-1,-1;\omega) +G(-1/\xi_\pi,-1,0,-1/\xi_\pi;\omega) -G(-1/\xi_\pi,-1,0,-1;\omega) &&\notag\\*
 &\hspace{4.5em}-2G(-1/\xi_\pi,0,-1/\xi_\pi,-1;\omega) -G(-1/\xi_\pi,0,-1,-1/\xi_\pi;\omega) +G(-1/\xi_\pi,0,-1,-1;\omega) &&\notag\\*
 &\hspace{4.5em}+G(-1/\xi_\pi,0,0,-1;\omega) -G(-1,-1/\xi_\pi,-1/\xi_\pi,-1/\xi_\pi;\omega) -G(-1,-1/\xi_\pi,-1/\xi_\pi,-1;\omega) &&\notag\\*
 &\hspace{4.5em}-2G(-1,-1/\xi_\pi,-1,-1/\xi_\pi;\omega) +2G(-1,-1/\xi_\pi,-1,-1;\omega) +G(-1,-1/\xi_\pi,0,-1/\xi_\pi;\omega) &&\notag\\*
 &\hspace{4.5em}-G(-1,-1/\xi_\pi,0,-1;\omega) +G(-1,-1,-1,-1/\xi_\pi;\omega) -G(-1,-1,0,-1/\xi_\pi;\omega) &&\notag\\*
 &\hspace{4.5em}-G(-1,0,-1/\xi_\pi,-1/\xi_\pi;\omega) +G(-1,0,-1/\xi_\pi,-1;\omega) +G(-1,0,-1,-1/\xi_\pi;\omega) &&\notag\\*
 &\hspace{4.5em}-G(0,-1/\xi_\pi,-1/\xi_\pi,-1;\omega) -2G(0,-1/\xi_\pi,-1,-1;\omega) +G(0,-1/\xi_\pi,0,-1;\omega) -G(0,0,-1/\xi_\pi,-1;\omega)\bigr] &&\notag\\
 &\hspace{3.5em}-144(1-\omega)(1-z^2)\bigl[G(-1/\xi_\pi,-1;\omega) +2G(0,-1,-1/\xi_\pi;\omega)\bigr] &&\notag\\
 &\hspace{3.5em}+144\bigl(1-z^2\bigr) (1-\omega)(1+\xi_\pi)\bigl[2G(-1,-1/\xi_\pi,-1/\xi_\pi,-1/\xi_\pi;\omega) -G(-1,-1,-1,-1/\xi_\pi;\omega) &&\notag\\*
 &\hspace{4.5em}+G(-1,-1,0,-1/\xi_\pi;\omega) +G(-1,0,-1,-1/\xi_\pi;\omega) -G(-1,0,0,-1/\xi_\pi;\omega) &&\notag\\*
 &\hspace{4.5em}+2G(0,-1,-1/\xi_\pi,-1/\xi_\pi;\omega) +G(0,-1,-1,-1/\xi_\pi;\omega) -G(0,-1,0,-1/\xi_\pi;\omega) +G(0,0,-1,-1/\xi_\pi;\omega)\bigr] &&\notag\\
 &\hspace{3.5em}-576(1-z)(\omega^2-z^2) G(0,-1,-1/\xi_\pi;\omega) &&\notag\\
 &\hspace{3.5em}-288(1-\xi_\pi)(1-z^2)\bigl[G(-1,-1/\xi_\pi,-1/\xi_\pi;\omega) +G(-1,-1,-1/\xi_\pi;\omega) -G(-1,0,-1/\xi_\pi;\omega)\bigr] &&\notag\\
 &\hspace{3.5em}-96\bigl(8 \omega^2 z-13 z^3+\xi_\pi \bigl(13-13 z^2\bigr)+5 z\bigr) G(-1,-1/\xi_\pi;\omega). &&\label{eq:numerator-planar-mix}
\end{flalign}

\end{subequations}

\par\smallskip

\begin{subequations}\label{eq:numerator-nonplanar}

\begin{flalign}
 &N_{\rm NP}^{\rm HPL}(x,\omega)= -3\bigl(73 \omega (\omega-z) (\omega+z)-216 \zeta_3 \bigl(3 \omega^3-2 \omega z^2-\omega-\xi_\pi z^3+\xi_\pi z\bigr)\bigr) &&\notag\\
 &\hspace{3.5em}-8\omega(1-\omega^2)\bigl[41G(-1;\omega) -3G(-1,-1;\omega) -36G(-1,1;\omega) -129G(0,-1;\omega)\bigr] &&\notag\\
 &\hspace{3.5em}+432\xi_\pi \bigl(z-z^3\bigr)\bigl[G(0,-1,1;\omega) +G(0,0,-1;z) -G(0,0,-1;\omega)\bigr] &&\notag\\
 &\hspace{3.5em}-432\xi_\pi (1+z)(1-z^2) G(-1,0,1;z) &&\notag\\
 &\hspace{3.5em}+72\bigl(-3 \xi_\pi^2-8 \omega^3+z^2 \bigl(3 \xi_\pi^2+9 \omega^2+6 \omega-3 z^2\bigr)-9 \omega^2+2 \omega+3\bigr)\bigl[G(-1,0,-1,1;\omega) &&\notag\\*
 &\hspace{4.5em}-G(-1,0,0,-1;\omega) -G(-1,0,0,1;\omega) +G(-1,0,1,-1;\omega)\bigr] &&\notag\\
 &\hspace{3.5em}-144\omega(1-2\omega^2+z^2)\bigl[4G(0,-1;\omega) +G(0,-1,-1,1;\omega) +G(0,-1,1,-1;\omega) +G(0,-1,1,1;\omega) &&\notag\\*
 &\hspace{4.5em}+2G(0,0,-1,-1;z) -2G(0,0,-1,-1;\omega) +2G(0,0,-1,1;\omega) +3G(0,0,0,-1;z) -3G(0,0,0,-1;\omega)\bigr] &&\notag\\
 &\hspace{3.5em}+2\omega (z-1) \bigl(2 \omega^2-z^2-1\bigr)\bigl[73G(-1;z) -48G(-1,-1;z) +72G(-1,-1,0,-1;z) &&\notag\\*
 &\hspace{4.5em}-72G(-1,0,-1,-1;z) +144G(-1,0,1,1;z) -168G(0,-1;z) &&\notag\\*
 &\hspace{4.5em}-72G(0,-1,0,-1;z) +144G(0,-1,0,1;z) +72G(0,0,-1,-1;z)\bigr] &&\notag\\
 &\hspace{3.5em}-72\omega (z-1) \bigl(\omega^2+z\bigr)\bigl[4G(-1,0,0,1;z) -11G(0,-1;z)\bigr] &&\notag\\
 &\hspace{3.5em}+144\omega(z-1)\bigl[4\omega^2-(z-1)^2\bigr]\bigl[2G(-1,-1,0,1;z) -G(-1,0,0,-1;z)\bigr] &&\notag\\
 &\hspace{3.5em}+216\bigl(3 z^2 \zeta_3 \bigl(\xi_\pi^2+3 \omega^2+2 \omega\bigr)-\zeta_3 \bigl(3 \xi_\pi^2+8 \omega^3+9 \omega^2-2 \omega-3\bigr)-3 z^4 \zeta_3\bigr) G(-1;\omega) &&\notag\\
 &\hspace{3.5em}+576\omega z(2-3\omega^2+z^2) G(0,-1,0,1;z) &&\notag\\
 &\hspace{3.5em}+576\omega z(1-\omega^2) G(0,-1;z) &&\notag\\
 &\hspace{3.5em}+8\omega (\omega+1) \bigl(1-z^2\bigr)\bigl[70G(-1;\omega) +12G(-1,-1;\omega) -15G(0,-1;\omega)\bigr] &&\notag\\
 &\hspace{3.5em}-18\omega(1-z^2)\bigl[21G(-1;z) -20G(-1,-1;z)\bigr] &&\notag\\
 &\hspace{3.5em}-18\omega z(1-z^2)\bigl[23G(-1;z) -16G(-1,-1;z)\bigr] &&\notag\\
 &\hspace{3.5em}-432\omega(z-1)\zeta_3\bigl[4\omega^2-(z-1)^2\bigr] G(-1;z). &&\label{eq:numerator-nonplanar-hpl}
\end{flalign}
\setlength{\jot}{1pt}

\par\smallskip
\Needspace{4\baselineskip}
\begin{flalign}
 &N_{\rm NP}^{\rm mix}(x,\omega)= -120\omega(1-\omega^2) G(-1,-1/\xi_\pi;\omega) &&\notag\\
 &\hspace{3.5em}-432\bigl(1-z^2\bigr) (\xi_\pi+z)\bigl[G(-1,0,-1/\xi_\pi;\omega) -G(-1,1,-1/\xi_\pi;\omega) -G(0,-1,-1/\xi_\pi;\omega)\bigr] &&\notag\\
 &\hspace{3.5em}-432\xi_\pi (1+z)(1-z^2)\bigl[G(-1/\xi_\pi,-1,1;\omega) &&\notag\\*
 &\hspace{4.5em}-G(-1/\xi_\pi,-1,1/\xi_\pi;\omega) -G(-1/\xi_\pi,0,-1;\omega) +G(0,-1,-1/\xi_\pi;\omega)\bigr] &&\notag\\
 &\hspace{3.5em}-48\bigl(2 \omega^3 z-\omega z^3-\omega z-z^3+z\bigr)\bigl[2G(-1,-1/\xi_\pi;\omega) -3G(-1,-1/\xi_\pi,-1,1;\omega) &&\notag\\*
 &\hspace{4.5em}+3G(-1,-1/\xi_\pi,-1,1/\xi_\pi;\omega) +3G(-1,-1/\xi_\pi,0,-1;\omega) &&\notag\\*
 &\hspace{4.5em}+3G(-1,-1/\xi_\pi,0,1;\omega) -6G(-1,-1/\xi_\pi,0,1/\xi_\pi;\omega) -3G(-1,-1/\xi_\pi,1,-1;\omega) &&\notag\\*
 &\hspace{4.5em}+3G(-1,-1/\xi_\pi,1,1/\xi_\pi;\omega) -3G(-1,-1,0,-1/\xi_\pi;\omega) +3G(-1,-1,1,-1/\xi_\pi;\omega) &&\notag\\*
 &\hspace{4.5em}-6G(-1,0,-1/\xi_\pi,-1/\xi_\pi;\omega) -3G(-1,0,0,-1/\xi_\pi;\omega) +3G(-1,0,1,-1/\xi_\pi;\omega) &&\notag\\*
 &\hspace{4.5em}+6G(-1,1,-1/\xi_\pi,-1/\xi_\pi;\omega) +3G(-1,1,-1,-1/\xi_\pi;\omega) -6G(-1,1,0,-1/\xi_\pi;\omega) &&\notag\\*
 &\hspace{4.5em}+3G(-1,1,1,-1/\xi_\pi;\omega) +6G(0,-1,-1/\xi_\pi,-1/\xi_\pi;\omega) +3G(0,-1,-1,-1/\xi_\pi;\omega) &&\notag\\*
 &\hspace{4.5em}-9G(0,-1,0,-1/\xi_\pi;\omega) +6G(0,-1,1,-1/\xi_\pi;\omega) +9G(0,0,-1,-1/\xi_\pi;\omega)\bigr] &&\notag\\
 &\hspace{3.5em}-72\bigl(-3 \xi_\pi^2-8 \omega^3+z^2 \bigl(3 \xi_\pi^2+9 \omega^2+6 \omega-3 z^2\bigr)-9 \omega^2+2 \omega+3\bigr)\bigl[G(-1,-1/\xi_\pi,-1,1;\omega) &&\notag\\*
 &\hspace{4.5em}-G(-1,-1/\xi_\pi,-1,1/\xi_\pi;\omega) -G(-1,-1/\xi_\pi,0,-1;\omega) -G(-1,-1/\xi_\pi,0,1;\omega) &&\notag\\*
 &\hspace{4.5em}+2G(-1,-1/\xi_\pi,0,1/\xi_\pi;\omega) +G(-1,-1/\xi_\pi,1,-1;\omega) -G(-1,-1/\xi_\pi,1,1/\xi_\pi;\omega) &&\notag\\*
 &\hspace{4.5em}+G(-1,0,-1,-1/\xi_\pi;\omega) -2G(-1,0,0,-1/\xi_\pi;\omega) +G(-1,0,1,-1/\xi_\pi;\omega)\bigr] &&\notag\\
 &\hspace{3.5em}-144\omega (z-1) \bigl(2 \omega^2-z^2-1\bigr)\bigl[G(-1/\xi_\pi,-1/\xi_\pi,-1,-1/\xi_\pi;\omega) -G(-1/\xi_\pi,-1/\xi_\pi,-1,-1;\omega) &&\notag\\*
 &\hspace{4.5em}+3G(-1/\xi_\pi,-1/\xi_\pi,0,-1;\omega) -G(-1/\xi_\pi,-1,-1/\xi_\pi,-1/\xi_\pi;\omega) +G(-1/\xi_\pi,-1,-1/\xi_\pi,-1;\omega) &&\notag\\*
 &\hspace{4.5em}-G(-1/\xi_\pi,-1,-1,1;\omega) +G(-1/\xi_\pi,-1,-1,1/\xi_\pi;\omega) -G(-1/\xi_\pi,-1,1,-1;\omega) &&\notag\\*
 &\hspace{4.5em}-G(-1/\xi_\pi,-1,1,1;\omega) +2G(-1/\xi_\pi,-1,1/\xi_\pi,1/\xi_\pi;\omega) -G(-1/\xi_\pi,0,-1/\xi_\pi,-1;\omega) &&\notag\\*
 &\hspace{4.5em}-2G(-1/\xi_\pi,0,-1,-1/\xi_\pi;\omega) +2G(-1/\xi_\pi,0,-1,-1;\omega) -G(-1/\xi_\pi,0,0,-1;\omega) &&\notag\\*
 &\hspace{4.5em}-G(0,-1/\xi_\pi,-1,-1/\xi_\pi;\omega) +G(0,-1/\xi_\pi,-1,-1;\omega) -2G(0,-1/\xi_\pi,-1,1;\omega) &&\notag\\*
 &\hspace{4.5em}+2G(0,-1/\xi_\pi,-1,1/\xi_\pi;\omega) +G(0,-1/\xi_\pi,0,-1;\omega) -G(0,-1,-1/\xi_\pi,-1/\xi_\pi;\omega) &&\notag\\*
 &\hspace{4.5em}-G(0,-1,-1/\xi_\pi,-1;\omega) -G(0,-1,-1,-1/\xi_\pi;\omega) +G(0,0,-1/\xi_\pi,-1;\omega) -2G(0,0,-1,-1/\xi_\pi;\omega)\bigr] &&\notag\\
 &\hspace{3.5em}-288\omega (z-1) \bigl(\omega^2+z\bigr)\bigl[2G(-1/\xi_\pi,-1/\xi_\pi,0,-1;\omega) -G(-1/\xi_\pi,-1,0,-1/\xi_\pi;\omega) &&\notag\\*
 &\hspace{4.5em}+G(-1/\xi_\pi,-1,0,1/\xi_\pi;\omega) -G(-1/\xi_\pi,0,-1,-1/\xi_\pi;\omega) &&\notag\\*
 &\hspace{4.5em}-G(-1/\xi_\pi,0,-1,1/\xi_\pi;\omega) -2G(-1/\xi_\pi,0,0,-1;\omega)\bigr] &&\notag\\
 &\hspace{3.5em}+144\omega(z-1)\bigl[4\omega^2-(z-1)^2\bigr]\bigl[2G(-1/\xi_\pi,-1/\xi_\pi,-1,1;\omega) -2G(-1/\xi_\pi,-1/\xi_\pi,-1,1/\xi_\pi;\omega) &&\notag\\*
 &\hspace{4.5em}-G(-1/\xi_\pi,-1,1,-1/\xi_\pi;\omega) +G(-1/\xi_\pi,-1,1,1/\xi_\pi;\omega) -2G(-1/\xi_\pi,0,-1,1;\omega)\bigr] &&\notag\\
 &\hspace{3.5em}+576\omega z(2-3\omega^2+z^2)\bigl[G(0,-1/\xi_\pi,-1,1;\omega) -G(0,-1/\xi_\pi,-1,1/\xi_\pi;\omega) &&\notag\\*
 &\hspace{4.5em}-G(0,-1/\xi_\pi,0,-1;\omega) +G(0,-1,0,-1/\xi_\pi;\omega) -G(0,-1,1,-1/\xi_\pi;\omega)\bigr] &&\notag\\
 &\hspace{3.5em}-648\omega z(1-\omega^2) G(-1,-1/\xi_\pi;\omega) &&\notag\\
 &\hspace{3.5em}+24\omega (\omega+1) \bigl(1-z^2\bigr)\bigl[3G(-1/\xi_\pi,-1;\omega) -2G(-1,-1/\xi_\pi;\omega)\bigr] &&\notag\\
 &\hspace{3.5em}-576\omega(1-z^2) G(-1/\xi_\pi,-1;\omega) &&\notag\\
 &\hspace{3.5em}-432\omega z(1-z^2) G(-1/\xi_\pi,-1;\omega). &&\label{eq:numerator-nonplanar-mix}
\end{flalign}

\end{subequations}

\par\smallskip

\begin{subequations}\label{eq:numerator-beta}

\begin{flalign}
 &N_\beta^{\rm HPL}(x,\omega)= -8(1+\omega)(1-2\omega+z^2)\bigl[100G(-1;\omega) -6G(-1,-1;\omega) -9G(-1,-1,-1;\omega) &&\notag\\*
 &\hspace{4.5em}+9G(-1,0,-1;\omega) -42G(0,-1;\omega) +9G(0,-1,-1;\omega) +9G(0,0,-1;\omega)\bigr] &&\notag\\
 &\hspace{3.5em}+2(z-1) \bigl(2 \omega^2-z^2-1\bigr)\bigl[247G(-1;z) -174G(-1,-1;z) +72G(-1,-1,-1;z) &&\notag\\*
 &\hspace{4.5em}-168G(0,-1;z) +72G(0,-1,-1;z) +36G(0,0,-1;z)\bigr] &&\notag\\
 &\hspace{3.5em}+3\bigl(1-\omega^2\bigr)\bigl[457 -24G(-1;\omega) +48G(-1,-1;\omega)\bigr] &&\notag\\
 &\hspace{3.5em}-3\bigl(1-z^2\bigr)\bigl[457 -126G(-1;z) +60G(-1,-1;z)\bigr] &&\notag\\
 &\hspace{3.5em}-18z(1-z^2)\bigl[17G(-1;z) -2G(-1,-1;z)\bigr]. &&\label{eq:numerator-beta-hpl}
\end{flalign}

\begin{flalign}
 &N_\beta^{\rm mix}(x,\omega)= -24(z-1)\bigl[1-2\omega^2+z^2+(1+z)(\xi_\pi-\omega)\bigr]\bigl[14G(-1,-1/\xi_\pi;\omega) &&\notag\\*
 &\hspace{3.5em}-6G(-1,-1/\xi_\pi,-1/\xi_\pi;\omega) -3G(-1,-1,-1/\xi_\pi;\omega) +3G(-1,0,-1/\xi_\pi;\omega) -3G(0,-1,-1/\xi_\pi;\omega)\bigr]. &&\label{eq:numerator-beta-mix}
\end{flalign}

\end{subequations}

\endgroup

\clearpage
\begingroup
\baselineskip=13.5pt
\setlength{\jot}{3pt}
\section{Conformal reconstruction of the two-loop hard coefficient}
\label{sec:s-conformal}

We determine the three color structures in Eq.~\eqref{eq:color} by reconstructing
the hard coefficient at the QCD critical point and then returning to four dimensions. We use the nonsinglet axial-vector
operator $O_A$ of Sec.~\ref{sec:factorization}, which evolves with the same
kernel as its vector counterpart~\cite{BraunAxial}.
In $d=4-2\epsilon_*$ dimensions, with
$\epsilon_*=-\beta_0a_s+O(a_s^2)$, conformal symmetry fixes the coefficients of total
derivatives in terms of the forward Wilson coefficients of the primaries~\cite{MuellerTwoPhoton,BraunManashovCritical}.
The forward input consists of the odd moments ($N=n+1$, $n$ even) of the
polarized nonsinglet $g_1$ coefficient function~\cite{ZijlstraVanNeerven}.
In four dimensions these coincide through two loops with the corresponding
moments of charge-averaged $F_3$~\cite{MochDIS,BorsaDIS}.

We sum the primaries and their descendants in the light-ray representation~\cite{BraunPion,BraunDDVCS}.
For one photon ordering, the virtualities enter only through
$Y_j=[-(\ln D+L_F)/2]^j/(j!\,D)$, with $D=1-\omega\xi_\pi$.
The only unknown is the canonically invariant kernel $\widehat K_A^{(2)}$. We obtain
\begin{equation}
\begin{aligned}[b]
 T_{*,\rm branch}^{(2)}
 &=Y_0\mathbin{\widetilde{\otimes}}\left(\widehat K_A^{(2)}
 +[\widehat K_A^{(1)},\ln|z_{12}|](\beta_0\mathbb I+\tfrac12 H_1)+\widehat K_A^{(1)}X_1+X_2+\tfrac12 X_1^2\right)\\
 &\quad+Y_1\mathbin{\widetilde{\otimes}}\left(H_2^{\rm rot}+H_1\widehat K_A^{(1)}+H_1X_1\right)
 +Y_2\mathbin{\widetilde{\otimes}} H_1^2 .
\end{aligned}
\label{eq:s-conformal-branch}
\end{equation}
The rotation $e^{\mathbb X}$, with $\mathbb X=a_s X_1+a_s^2 X_2+\cdots$,
accounts for the conformal anomaly~\cite{BraunERBL}. The rotated evolution kernels
are $H_1=H^{(0)}$ of Eq.~\eqref{eq:s-da-evolution} and $H_2^{\rm rot}$.
Products denote composition and $z_{12}=z_1-z_2$ is the light-ray separation.
In $\widehat K_A^{(1)}=3C_F(\widehat{\mathcal H}-3\mathbb I)$, $\mathbb I$ is the identity
and $\widehat{\mathcal H}$ has eigenvalue $2\sum_{k=1}^N 1/k$.

In each color channel, conformal invariance restricts the interior weight $\chi$
to a function of the cross ratio $\tau$~\cite{BraunPion,BraunDDVCS}.
The corresponding integral operator acts on a hard coefficient $f$ as
\begin{equation}
 (f\mathbin{\widetilde{\otimes}}\mathbb K_\chi)(x)=
 \int_0^1d\alpha\int_0^{1-\alpha}d\beta\,\chi(\tau)
 f\bigl(\beta+(1-\alpha-\beta)x\bigr),\qquad
 \tau=\frac{\alpha\beta}{(1-\alpha)(1-\beta)}.
 \label{eq:s-conformal-action}
\end{equation}

We determine the planar and $\beta_0$ parts of the invariant kernel
by matching its spectrum to polarized DIS. The forward coefficients must be
evaluated at the same critical point as the nonforward amplitude. Inserting
$\epsilon_*=-\beta_0a_s+O(a_s^2)$ into the one-loop DIS coefficient thus
induces a two-loop contribution~\cite{BraunPion,BraunDDVCS},
\begin{equation}
 C_{g_1,*}^{(2)}(N)=C_{g_1}^{(2)}(N)-\beta_0 C_{g_1}^{(1,1)}(N),
 \label{eq:dis-star}
\end{equation}
where $C_{g_1}^{(1,1)}(N)$ is the coefficient of $\epsilon$ in the renormalized
one-loop DIS moment. We use the same axial-vector prescription for the
forward and nonforward coefficients. The matching in the rotated basis
gives the eigenvalues at shifted conformal spin~\cite{BraunDDVCS}. To extract the
canonical kernel, we remove the shift represented by the commutator in
Eq.~\eqref{eq:s-conformal-branch}. In the $\beta_0$ channel this amounts to subtracting
$\beta_0\partial_N\widehat K_A^{(1)}(N)$ from the two-loop eigenvalues.
We then invert the $C_F\beta_0$ moments to obtain the light-ray kernel.

For the planar kernel, we compare polarized and transverse vector DIS moments~\cite{BraunDDVCS}
in the same rotated basis. Accounting for the shift in conformal spin and
the one-loop difference $C_{g_1}^{(1)}(N)-C_{F_1}^{(1)}(N)=-2C_F J_N$, we obtain
\begin{equation}
 \widehat K_{A,\rm P}^{(2)}(N)-\widehat K_{V,\rm P}^{(2)}(N)
 =\frac53 J_N-8J_N^2,\qquad J_N=\frac{1}{N(N+1)}.
 \label{eq:s-conformal-planar}
\end{equation}
In Eq.~\eqref{eq:s-conformal-action}, the weights
$1$ and $-\ln(1-\tau)$ have eigenvalues $J_N$ and $J_N^2$, respectively~\cite{BraunDDVCS}.
The axial correction to the planar weight is therefore
$\Delta\chi_{\rm P}(\tau)=5/3+8\ln(1-\tau)$.

For the nonplanar kernel $\widehat K_{A,\rm NP}^{(2)}=c_{\rm id}\mathbb I+c_H\widehat{\mathcal H}+\mathbb K_\chi$,
we extract $\chi$ from the singly virtual coefficient.
At $\omega=1$ and $\mu_F^2=2\bar Q^2$, the conventions of Ref.~\cite{BraunPion} give
$Y_j^{\rm sv}=2Y_j=[-\ln(1-x)/2]^j/[j!(1-x)]$.
One-loop products carry only $C_F^2$, so we subtract the nonplanar part of
$Y_0^{\rm sv}\mathbin{\widetilde{\otimes}} X_2+Y_1^{\rm sv}\mathbin{\widetilde{\otimes}} H_2^{\rm rot}$ and its
$x\leftrightarrow1-x$ reflection. This isolates the action of the nonplanar kernel on
$f(x)=1/(1-x)$ and its reflection. Only the first ordering has a right-hand cut.
Let $\rho(u)$ be its discontinuity at
$x=1/(1-u)$ divided by $2\pi i(1-u)$. The denominator in
Eq.~\eqref{eq:s-conformal-action} becomes $[\alpha-u(1-\beta)]/(1-u)$,
so the cut sets $\alpha=u(1-\beta)$. Changing variables from $\beta$ to
$\tau=u\beta/(1-u+u\beta)$ gives, for $0<u<1$,
\begin{equation}
 \frac{u\rho(u)}{1-u}=-c_H+\int_0^u\frac{\chi(\tau)}{(1-\tau)^2}\,d\tau,\qquad
 \chi(u)=(1-u)^2\frac{d}{du}\left[\frac{u\rho(u)}{1-u}\right].
\label{eq:conformal-bulk}
\end{equation}

The identity contributes only a pole at $x=1$, and differentiation removes $-c_H$.
The singly virtual discontinuity thus determines $\chi(\tau)$ uniquely.
With $L=\ln(1-\tau)$, we obtain
\begin{equation}
\begin{aligned}[b]
 \chi(\tau)={}&-\frac29+16\zeta_2+14\zeta_3+(2\zeta_2-7)\ln\tau
 +6(1-\zeta_2)L+(4+6\zeta_2)\tau\\
 &-24\frac{\zeta_2-\operatorname{Li}_2(\tau)}{1-\tau}
 +\left(\frac2\tau-4\tau-16\right)\operatorname{Li}_2(\tau)
 -\left(\frac2\tau+2\tau+4\right)L^2\\
 &+2\operatorname{Li}_3(\tau)+2L\operatorname{Li}_2(\tau)+\frac43 L^3 .
\end{aligned}
\label{eq:s-conformal-density}
\end{equation}
At large $N$, the interior moments and parity-dependent rotation and evolution
terms vanish~\cite{BraunERBL}. Since vector and axial-vector DIS share the same
threshold logarithms and virtual terms~\cite{MochDIS}, matching to the vector spectrum~\cite{BraunDDVCS} gives
\begin{equation}
 c_H=\frac{35}{9}-14\zeta_3,\qquad
 c_{\rm id}=-\frac{35}{4}+54\zeta_3-\frac{32}{3}\zeta_2-\frac{33}{5}\zeta_2^2.
 \label{eq:s-conformal-endpoints}
\end{equation}

We now insert all three kernels into Eq.~\eqref{eq:s-conformal-branch}
and average over the two photon orderings to obtain $T_*^{(2)}$.
To return to four dimensions, we calculate the renormalized
one-loop hard coefficient through $O(\epsilon)$ for general $x$ and $w$.
Since the Born coefficient is independent of $\epsilon$, we find~\cite{BraunPion,BraunDDVCS}
\begin{equation}
 T^{(2)}=T_*^{(2)}+\beta_0 T^{(1,1)},\qquad
 T^{(1,1)}=\left.\frac{\partial T^{(1)}(\epsilon)}{\partial\epsilon}\right|_{\epsilon=0}.
 \label{eq:physical-coefficient}
\end{equation}
The two one-loop corrections in Eqs.~\eqref{eq:dis-star} and
\eqref{eq:physical-coefficient} enter with opposite signs because the
forward DIS coefficient is continued to the critical point, whereas the
nonforward coefficient is continued back to four dimensions. Equation~\eqref{eq:scale}
then fixes the dependence on the two scales $\mu_F$ and $\mu_R$ separately.

We use GPL differential and shuffle
identities to bring the reconstruction and the NDR result to a common basis in
$w$ and $x-1/2$ and reduce the special values~\cite{PanzerHyperlogs,FTW}.
For arbitrary $\mu_F$ and $\mu_R$, the planar and $\beta_0$ terms
agree identically, while the nonplanar difference reduces to
\begin{equation}
 T_{\mathrm{NP,rec}}^{(2)}(x,w)
 -T_{\mathrm{NP,diag}}^{(2)}(x,w)=c\,T^{(0)}(x,w),
 \label{eq:conformal-difference}
\end{equation}
where $c$ is a constant. At $w=0$, the first polarized DIS
moment~\cite{GorishnyLarin} and the direct calculation both give $T_{\rm NP}^{(2)}=-1$.
Since $T^{(0)}(x,0)=1$, we conclude that $c=0$.
\endgroup

\end{document}